\documentclass[10pt,conference]{IEEEtran}

\usepackage{xspace}
\usepackage{balance}
\usepackage{amsmath}
\usepackage{amssymb}
\usepackage{amsthm}
\usepackage{amsfonts}
\usepackage{subcaption}
\DeclareCaptionLabelFormat{fullsub}{Figure~\thefigure#2:}
\usepackage{enumitem}
\usepackage{url}
\usepackage{multirow}
\usepackage{graphicx}       % Required for \rotatebox
\usepackage{threeparttable} % For table notes
\usepackage{booktabs}       % For professional tables
\usepackage{algorithm}
\usepackage{algorithmic}
\usepackage{pdflscape}
\usepackage[most]{tcolorbox}
\tcbuselibrary{breakable}
\usepackage{booktabs}
\usepackage{ulem}
\usepackage{makecell}
\usepackage{amsmath,amssymb}

\newtcolorbox{rqtakebox}[2][]{
breakable,
  colback=white,
  colframe=black,
  coltitle=white,
  title=\textbf{#2},
  fonttitle=\bfseries\small, % smaller title font
  fontupper=\footnotesize,
  colbacktitle=black,
  left=2pt,   % reduce internal padding
  right=2pt,
  top=2pt,
  bottom=2pt,
  arc=1.5mm,  % smaller corner rounding
  boxrule=0.8pt, % thinner border
  #1
}

\usepackage{xcolor}
\newif\ifrevision \revisiontrue
\ifrevision
\newcommand{\rev}[1]{{\color{black}#1}}

\else
\newcommand{\rev}[1]{#1}

\fi
\newcommand{\fw}[1] {{\textcolor{black}{#1}}}
\newcommand{\subpara}[1]{%
  {\textit{\uline{#1.}}\,}
}

\newcommand{\method}[1]{\textsc{#1}\xspace}
\newcommand{\ourname}{\method{SATER}}
\newcommand{\dataset}[1]{\textsc{#1}\xspace}
\newcommand{\ourdata}{\dataset{RAW}}

\title{Requirements as Oracle: Agentic Exploration over Simulated Software for Acceptance Test Generation}

\author{
\IEEEauthorblockN{Fanyu Wang\textsuperscript{1}, Chetan Arora\textsuperscript{1,*}, Yonghui Liu\textsuperscript{2}, Chakkrit Tantithamthavorn\textsuperscript{1},\\ Aldeida Aleti\textsuperscript{1}, Yutan Huang\textsuperscript{1}, Zhenchang Xing\textsuperscript{3}}
\IEEEauthorblockA{\textsuperscript{1}Monash University, Australia \quad
\textsuperscript{2}Australian National University, Australia \quad
\textsuperscript{3}CSIRO's Data61, Australia\\
fanyu.wang@monash.edu, chetan.arora@monash.edu, Yonghui.Liu@anu.edu.au, chakkrit@monash.edu,\\
aldeida.aleti@monash.edu, Yutan.Huang1@monash.edu, zhenchang.xing@data61.csiro.au}
}

\IEEEoverridecommandlockouts
\IEEEpubid{\makebox[\columnwidth][l]{\footnotesize\textsuperscript{*}Corresponding author: Chetan Arora (chetan.arora@monash.edu).}\hspace{\columnsep}\makebox[\columnwidth]{}}

\begin{document}

\maketitle

\begin{abstract}
Acceptance testing checks whether a software system behaves as its stakeholders intended, and like any testing, it needs an oracle, a trustworthy reference for what correct behaviour is. For acceptance testing, this oracle is the requirements and design, not the implementation, because the implementation is the artifact under test, and consulting its behaviour while generating tests can cause a defect to become the expected result. During generation, the generator, e.g., a single-pass LLM approach, has no trustworthy signal about which state an action should produce or whether that action tests a requirement worth covering, tending to produce two kinds of flawed output: generic interaction steps that look plausible but miss requirements-specific details and corner cases, and a single likely trajectory that optimises the next plausible step instead of covering the diverse aspects a requirement implies. We present \ourname (\underline{S}imulated \underline{A}cceptance \underline{T}esting via \underline{E}xploration from \underline{R}equirements), an execution-free framework that reframes acceptance test generation as lookahead exploration over specified behaviour and supplies the missing oracle from the specification itself. \ourname{} operationalises this through specialised agents. An \texttt{Elite} agent proposes requirements-relevant actions, a \texttt{Model} agent predicts the resulting state from the design to give the search a simulated environment, and a \texttt{Critic} agent judges from the requirements whether an action is valid and advances coverage, while a \texttt{Discriminator} validates whole trajectories before they become scenarios. We embed these roles in a Monte Carlo Tree Search \rev{that expands each state with distinct, sibling-aware actions and} explores diverse requirements aspects rather than a single best path. To enable reproducible evaluation, we construct and release \ourdata{} (\underline{R}equirements-Augmented \underline{A}ndroid \underline{W}orld), the first benchmark for requirements-driven acceptance testing, with 10 real Android applications augmented with requirements specifications, design documentation, and practitioner-validated reference scenarios. Across multiple LLM backbones, including lightweight ones, \ourname{} improves coverage and scenario quality over single-agent RAG baselines under both automated and expert evaluation, with gains that hold regardless of backbone, indicating that the architecture rather than a stronger model drives the result.

\end{abstract}

\section{Introduction}
\label{sec:intro}

Acceptance testing assesses whether a software system meets the behaviour promised to its stakeholders before it is accepted or released~\cite{santos2018systematic,wang2025requirements}. The source of expected behaviour is therefore not the implementation itself, but the requirements, user stories, and design documentation that define what the system is supposed to do. This makes acceptance test generation different from many forms of automated test generation: the goal is not merely to produce inputs that execute code, but to produce user-level scenarios whose actions and expected outcomes are justified by the system specification. In practice, these scenarios are still largely curated by human testers~\cite{atoum2021challenges,cherekar2021future}. Recent LLM-based approaches reduce this effort by generating scenarios from natural-language (NL) requirements~\cite{wolf2025quality,korn2026reporting,huang2025prompt}, but most still treat the task as one-shot text generation rather than as systematic exploration over specified behaviour.

Consider a patient portal whose requirements state that a patient should be able to schedule a telehealth appointment with a clinician. A shallow-generated scenario might simply say: open the appointment page, choose a time slot, and confirm the booking. A useful acceptance suite should explore more of the requirements space: selecting a visit reason or clinicians by specialty or available time slots, confirming consent, checking that the appointment appears in the patient's profile, and verifying that confirmation details such as date, clinician and visit type are preserved after navigation. In this setting, the running application cannot be treated as the oracle for these expectations. If the implementation is faulty, it may show unavailable time slots, skip a required consent step or assign the wrong clinician. Observing such behaviour during generation would risk turning the defect into the expected result. Thus, while the implementation may be executed later when acceptance tests are run, its runtime behaviour should not define the expected behaviour during test generation.

This specification-grounded setting exposes a structural weakness in single-pass LLM acceptance test generation. After proposing an action such as ``select the next available telehealth slot,'' the generator needs to know what state should follow and whether the action advances requirements coverage. In execution-guided test generation, such feedback can often be obtained from the program under test. In acceptance test generation, however, the feedback must be inferred from requirements and design rather than from the unverified implementation. Without a trustworthy transition signal or a coverage-oriented exploration mechanism, one-shot generation tends to fall into two failure modes. First, \emph{surface-level generation} produces generic interaction steps that appear plausible but miss requirements-specific details, corner cases, and alternative flows~\cite{wu2025generating}. Second, \emph{limited-horizon generation} commits to a single likely trajectory and optimises the next plausible step rather than exploring diverse requirements aspects over a longer horizon~\cite{schafer2023empirical,tang2023survey}. These failures limit the reliability of automated acceptance testing, especially when requirements involve multiple interacting behaviours.

Our key observation is that requirements-driven acceptance test generation should be treated as lookahead behaviour exploration over specified behaviour, not as one-shot scenario writing. To explore, the generator must answer two questions at each step. First, if it takes a candidate action, what state should follow? Second, among several possible actions, which ones are worth pursuing because they are valid, requirements-relevant, and cover behaviour not already tested? In ordinary execution-guided agents, these answers can often be obtained by acting in the real environment and observing the result. In acceptance test generation, however, the unverified implementation cannot provide either answer safely: its next state may reflect a defect, and its observed behaviour cannot determine whether a requirement has been adequately tested. The next state should therefore be inferred from the design, while feedback for choosing among actions should be derived from the requirements. For example, in the patient portal, design documentation can indicate that selecting a telehealth slot should lead to a confirmation step, while the requirements determine whether that action meaningfully tests appointment scheduling or clinician matching. This separation allows the generator to explore possible test flows without letting the implementation become its own oracle.

We propose \ourname{} (\textbf{S}imulated \textbf{A}cceptance \textbf{T}esting via \textbf{E}xploration from \textbf{R}equirements), an execution-free framework for requirements-driven acceptance test generation. \ourname{} operationalises the separation above through specialised reasoning agents. The \texttt{Elite} agent proposes requirements-relevant user actions. The \texttt{Model} agent predicts the next software state from the design documentation, providing the search with a simulated environment in which to explore. The \texttt{Critic} agent evaluates whether each proposed action and predicted transition are valid with respect to the requirements and whether they advance requirements coverage. Finally, the \texttt{Discriminator} agent validates complete trajectories before they are converted into readable acceptance scenarios.

We embed these roles in Monte Carlo Tree Search (MCTS) to replace single-pass generation with systematic exploration. Each search node represents a simulated state-action step in a candidate test flow. \fw{During exploration, \texttt{Elite} proposes an action from the current state and requirements; \texttt{Model} then simulates the resulting state from the design, and \texttt{Critic} scores its transition validity and testing value. Selection and backpropagation favour trajectories that are both valid and useful for coverage.} Unlike generic MCTS formulations that search for a single optimal path, \ourname{} \rev{expands every node with several distinct actions before deepening it,} encouraging breadth-first exploration of requirements diversity.

% We embed these roles in Monte Carlo Tree Search (MCTS) to replace single-pass generation with systematic exploration. Each search node represents a simulated state-action step in a candidate test flow. During exploration, \texttt{Elite} proposes an action grounded in the current simulated state and the target requirements. During simulation, \texttt{Model} predicts the resulting state grounded in designs. \texttt{Critic} scores both transition validity and testing value for actions and states. During selection and backpropagation, the search favours trajectories that are both logically valid and useful for requirements coverage. Unlike generic MCTS formulations that search for a single optimal path, \ourname{} uses a depth-dependent approach to encourage breadth-first exploration of requirements diversity. 

%Dynamic knowledge retrieval further adapts the design context as the trajectory evolves, while hindsight feedback helps the action proposer refine weak flows and branch away from redundant ones.

The same setting also creates an evaluation problem. Assessing generated acceptance scenarios requires more than checking whether the steps are syntactically valid. The evaluator must know the requirements, the design intent, and reference scenarios that represent valid ways to satisfy the requirements, which cannot be simply generated from LLMs without any verification. Existing datasets provide only partial support for this. Hasan et al.~\cite{hasan2025automatic} pair high-level user stories with test cases, but the dataset is generated entirely by LLMs. Wang et al.~\cite{wang2025multi} release a subset of a user-story and acceptance-criteria dataset, but do not provide detailed requirements, design documentation, and reference test scenarios needed to evaluate context-aware acceptance test generation. As a result, current benchmarks cannot fully assess whether a generated scenario is grounded in the specification, follows valid design logic, and provides meaningful coverage of requirements.

To support reproducible evaluation, we construct and release \ourdata{} (\textbf{R}equirements-Augmented \textbf{A}ndroid \textbf{W}orld), a benchmark for requirements-driven acceptance testing. \ourdata{} contains 10 real Android applications augmented with requirements specifications, design documentation, and practitioner-validated reference test scenarios. The benchmark is designed to evaluate both reference coverage and valid novel behaviour: a generated scenario should receive credit when it covers established testing aspects and when it discovers a different valid test flow that satisfies the same requirements. This reflects the nature of acceptance testing, where one requirement may admit multiple correct scenarios rather than a single fixed output.

Our experiments on \ourdata{} show that \ourname{} substantially improves the generation of automated acceptance tests. Compared with single-agent RAG baselines, \ourname{} achieves higher coverage and better scenario quality under both automated and human evaluation. The gains hold across multiple LLM backbones, including lightweight models, suggesting that the improvement comes from the architecture rather than from a single stronger model. Ablation studies further show that MCTS and trajectory-level validation contribute complementary benefits: search improves requirements coverage, retrieval grounds later interaction steps, and the post-validation improves whole-trajectory validity.

In summary, this paper makes the following contributions:

\begin{itemize}[topsep=0em, leftmargin=*]
    \item We formulate requirements-driven acceptance test generation as specification-grounded lookahead exploration, in which scenarios are generated from requirements and design rather than from the unverified implementation. To this end, we propose \ourname{}, an execution-free acceptance test generation framework that combines requirements-aware action proposal, design-grounded state simulation, requirements-grounded critique, and trajectory-level validation.

    \item We embed the agentic structure in a coverage-oriented MCTS procedure with \rev{sibling-aware expansion} and hindsight feedback, enabling systematic exploration of diverse requirements-relevant test flows.

    \item We construct and release \ourdata{}~\cite{repo}, a benchmark of 10 real Android applications with requirements specifications, design documentation, and practitioner-validated reference test scenarios for requirements-driven acceptance testing.

    \item We evaluate \ourname{} against single-agent baselines and ablated variants, showing improved coverage and scenario quality across multiple LLM backbones and confirming that all steps contribute to the final performance.
\end{itemize}
\section{Related Work}
\label{sec:related_work}

\subsection{Requirements-Driven Acceptance Test Generation}
\label{sec:background-req}

Requirements-driven acceptance testing uses requirements to validate whether a system satisfies stakeholder-intended behavior~\cite{wang2025requirements}. Earlier work mainly addressed this problem through model-based testing, where requirements are translated into formal or semi-formal models from which tests can be generated. For example, ReDSeT parses requirements written in Requirement Specification Language (RSL) to generate acceptance tests~\cite{Straszaketal2014}, while other model-driven approaches connect requirements models with automated test scripts to preserve traceability between specifications and executable tests~\cite{Macieletal2019,Ramleretal2019}. These methods reduce manual effort, but they depend on structured requirements or manually maintained models, which limit their applicability when requirements and design documents are primarily NL artifacts.
Recent LLM-based approaches relax this requirement by generating test scenarios directly from NL requirements and retrieved documentation~\cite{wolf2025quality,korn2026reporting,huang2025prompt}. However, most treat acceptance test generation as a single-pass problem: the model reads the available context and emits scenarios without systematically exploring alternative requirement-relevant flows. This is especially limiting for acceptance testing, where a single user story may include multiple valid happy paths, error paths, and edge cases. In contrast, SATER frames acceptance test generation as specification-grounded exploration, using simulated state-action trajectories and coverage-oriented exploration.

\subsection{World Models and Search-Based Planning}
\label{sec:background-world-models}

World models allow agents to reason about the consequences of actions without directly interacting with the real environment. In software engineering (SE), recent work has used this idea to support code generation and program repair by simulating execution-like behaviour. Code World Models, for example, learn from observation-action trajectories produced by interpreters, enabling models to reason about intermediate execution states before committing to code changes~\cite{Copetetal2025}. More broadly, planning in SE has long been studied as a search problem, including search-based software engineering techniques that optimise software artifacts or project decisions under explicit objectives~\cite{Krishnaetal2017,Saraivaetal2017,Chenetal2016}.

Modern repository-level agents combine learned feedback with search. Systems such as SWE-Search and RepoUnderstander use MCTS to explore alternative repository-level actions and select promising solution trajectories~\cite{antoniades2024swe,Maetal2024}. These frameworks assume that the agent can execute actions or obtain feedback from a verifiable environment, such as tests, interpreters, or repository states. Acceptance test generation differs in a crucial way: the implementation is the artifact being validated, so its observed behaviour cannot safely define the expected behaviour of generated tests. SATER, therefore, uses search differently. Its simulated state transitions are derived from design documentation, while action validity and coverage are assessed against requirements. This separation lets SATER recover the benefits of planning and exploration without treating the implementation as an oracle.

\section{Methodology}
\label{sec:methodology}

\begin{table}[t] \centering \caption{Summary of notation.} 
\label{tab:notation}
\footnotesize 
\setlength{\tabcolsep}{4pt} 
\renewcommand{\arraystretch}{0.9} 
\begin{tabular}{@{}ll@{\hspace{1.2em}}ll@{}} \toprule \textbf{Sym.} & \textbf{Meaning} & \textbf{Sym.} & \textbf{Meaning} \\ \midrule $\mathcal{R}$ & Functional requirements & $\mathcal{D}$ & Design documentation \\ $\mathbf{T}$ & Output test suite & $\sigma$ & Practitioner-facing scenario \\ $\tau$ & Internal search trajectory & $s_t, a_t$ & State, action at step $t$ \\ $\hat{s}_{t+1}$ & Predicted next state & $s_T$ & Terminal state \\ \addlinespace[2pt] $Q_t$ & Retrieval query set & $\mathcal{D}_t$ & Retrieved documents \\ $\mathcal{R}_{\text{story}}$ & User-story requirement & \rev{$K$} & \rev{Max.\ scenarios per req.} \\ $k^*$ & Adaptive-$k$ cutoff & $s_t^{\text{ui}}$ & UI description in $s_t$ \\ \addlinespace[2pt] $\texttt{Model}_\phi$ & State simulator & $\texttt{Elite}_\psi$ & Action proposer \\ $\texttt{Critic}_\omega$ & Action/transition scorer & $\mathcal{F}$ & Hindsight feedback \\ $c_{\text{wm}}$ & Model confidence & $V$ & Node value \\ $r_{\text{tran}}$ & Transition validity & $r_{\text{act}}$ & Action quality \\ $\mathcal{T}_{\text{flag}}$ & Terminal flag & $\mathcal{A}_{\text{siblings}}$ & Sibling actions \\ \addlinespace[2pt] $n$ & Search-tree node & $d$ & Node depth \\ $N(n)$ & Visit count of $n$ & $Q(n)$ & Mean value of $n$ \\ \rev{$C$} & \rev{UCT exploration constant} & $\mathcal{H}_{\text{node}}$ & Cached agent histories \\ \bottomrule \end{tabular} \vspace{-1em} \end{table}

\subsection{Problem Formulation} \label{sec:problem} Acceptance test generation takes requirements and design documentation as input and produces user-level scenarios that validate the system against those specifications. Let $\mathcal{R}=\{r_1,r_2,\dots,r_M\}$ denote the NL functional requirements, and let $\mathcal{D}$ denote the available design documentation, including UI specifications, functional specifications, and operation methods. The goal is to generate a test suite:
\begin{align}
\label{eq:suite_def}
\mathbf{T} = \textsc{Generate}(\mathcal{R},\mathcal{D}) = \{\sigma_1,\sigma_2,\dots,\sigma_N\},
\end{align}
where each $\sigma_i$ is a practitioner-facing acceptance scenario expressed in business language. Internally, SATER constructs each scenario from a simulated search trajectory:
\begin{align}
\label{eq:traj_def}
\tau_i = \langle (s_{i0},a_{i0}), (s_{i1},a_{i1}), \dots, (s_{iL},a_{iL}) \rangle ,
\end{align}
where $s_t \in \mathcal{S}$ is the observable software state at step $t$, such as the current screen, visible components, and available actions, and $a_t \in \mathcal{A}$ is a user action, such as selecting a time slot or checking that a message is shown. 
% The final scenario $\sigma_i$ is a readable rendering of $\tau_i$, not the raw trajectory itself. This distinction allows SATER to search over fine-grained state-action transitions while presenting the results as executable acceptance scenarios for practitioners.
\fw{The final scenario $\sigma_i$ is a readable rendering of $\tau_i$, so SATER searches fine-grained transitions while presenting practitioner-facing scenarios.}
A valid test suite should satisfy three properties. First, each action should be feasible in the state where it is proposed. Second, each predicted transition should be consistent with the design documentation. Third, the resulting suite should cover diverse requirements-relevant flows, including alternative and error paths and edge cases, as specified or implied by $\mathcal{R}$. %Because the implementation is not used as an oracle during generation, these properties must be assessed from $\mathcal{R}$ and $\mathcal{D}$ rather than from observed runtime behaviour.

% However, generating $\mathbf{T}$ solely from $\mathcal{R}$ and $\mathcal{D}$ is non-trivial. Without implementation access, the system must infer what UI states should exist, predict how actions transform states from incomplete specifications, and identify which requirement aspects remain untested across the space of possible test flows. These challenges motivate our multi-agent framework, where a \texttt{Model} agent simulates software states, an \texttt{Elite} agent proposes requirement-grounded actions, and a \texttt{Critic} agent evaluates quality and guides exploration, with MCTS providing systematic coverage across diverse test flows.

\subsection{\ourname Framework}
\label{sec:framework}

% \ourname{} generates acceptance scenarios in three stages. First, \textit{search} uses MCTS to explore requirements-relevant trajectories in a simulated software environment. Second, \textit{validation} uses a \texttt{Discriminator} to filter complete trajectories for logical consistency. Third, \textit{generation} converts validated trajectories into practitioner-readable acceptance scenarios.

\begin{figure*}[t]
\centering
\begin{subfigure}[c]{0.57\textwidth}
  \centering
  \includegraphics[width=\linewidth]{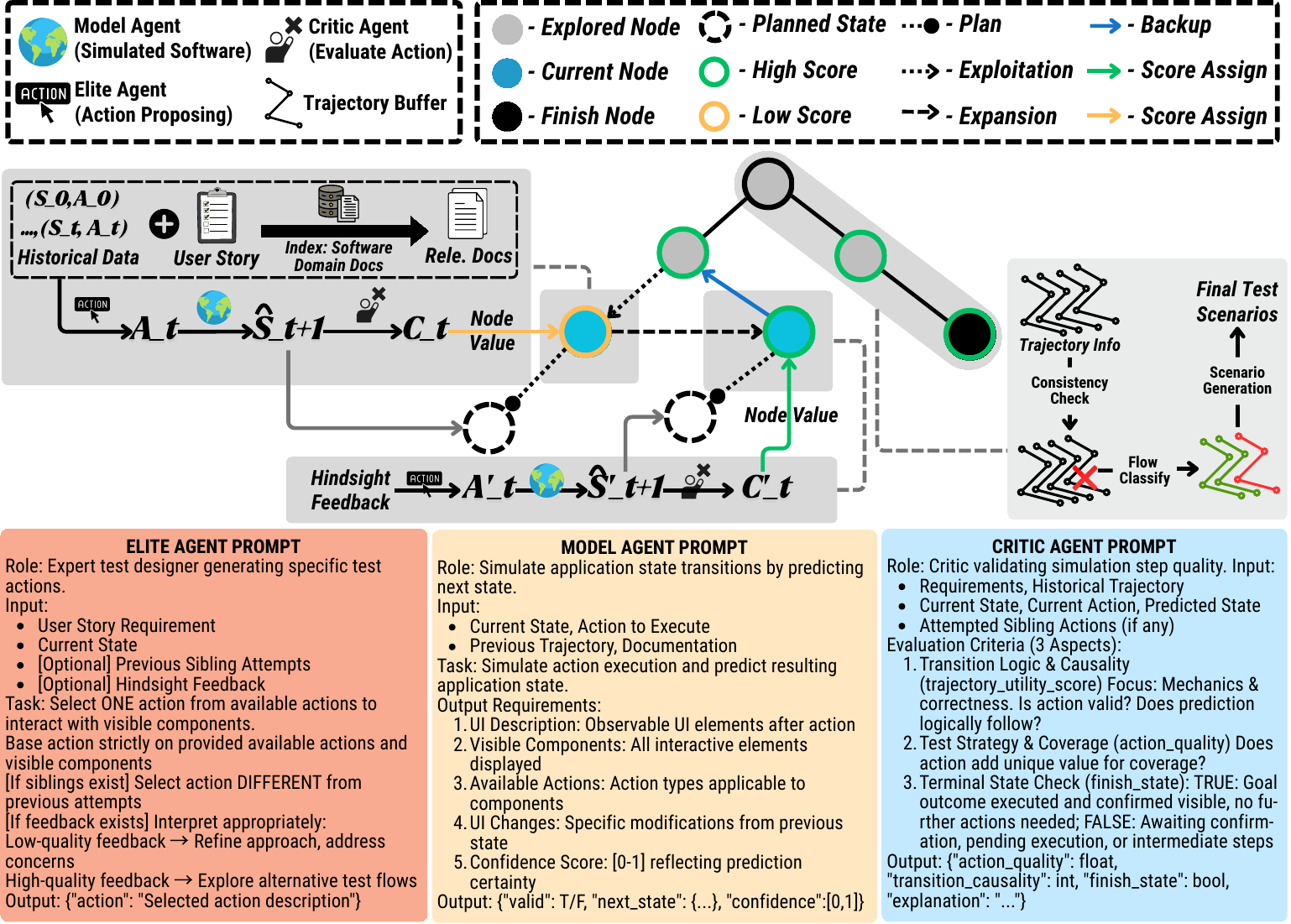}
  \caption{The \ourname{} framework architecture.}
  \label{fig:framework}
\end{subfigure}
\begin{subfigure}[c]{0.42\textwidth}
  \centering
  \includegraphics[width=\linewidth]{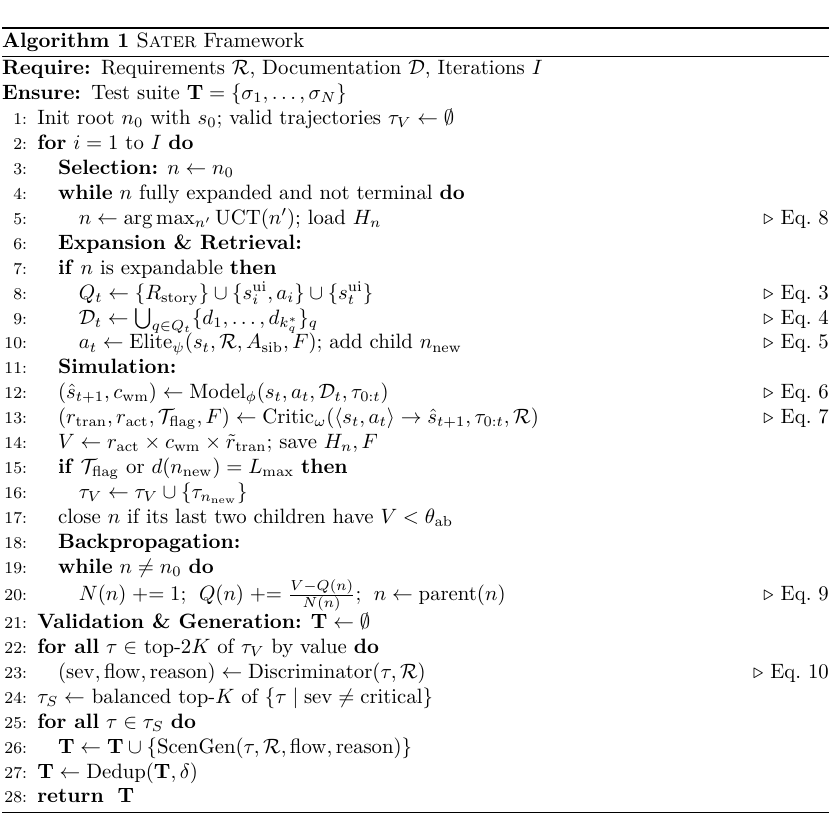}
  \caption{\ourname{} algorithm.}
  \label{alg:saber}
\end{subfigure}
\vspace{-1em}
\end{figure*}

% \subsubsection{Framework Overview}
% \label{sec:frame-over}

Figure~\ref{fig:framework} and Algorithm~\ref{alg:saber} summarise the framework. The search tree is rooted at an \rev{initial state $s_0$, the application's start page.}
Each node represents a simulated state-action step $(s_t, a_t)$ along with its scores. At a selected node, \texttt{Elite} proposes a relevant action using the current state, previously attempted sibling actions, and hindsight feedback $\mathcal{F}$ from \texttt{Critic}. \texttt{Model} then predicts the next state $\hat{s}_{t+1}$ from design documentation, without executing the implementation. \texttt{Critic} scores the action and transition against the requirements and determines whether the trajectory has reached a terminal state $s_T$. MCTS uses these scores to update node values and select future branches. After search, terminal trajectories are passed to \texttt{Discriminator} for whole-trajectory validation and then converted by scenario generator into business-language acceptance scenarios, e.g., Gherkin-style~\cite{gherkin_format}.
% Given-When-Then. 

\subsubsection{Dynamic Knowledge Retrieval}
\label{sec:retrieval}

\texttt{Model} relies on design documentation ($\mathcal{D}$) to predict state transitions in the simulated environment. A static retrieval step in standard RAG approaches~\cite{wang2025multi,arora2024generating} is insufficient, as the relevant design evidence changes as a trajectory develops. Early steps may require high-level functional specs, while later steps often require detailed interaction rules for the current screen. So, we retrieve documentation dynamically at each step\rev{, from the UI and functional specifications in $\mathcal{D}$, each indexed as a chunk}. For a node $n$ at step $t$, let $\tau_n=\langle(s_0,a_0),\dots,(s_{t-1},a_{t-1})\rangle$ be the trajectory from the root to $n$, and let $s_t$ be the current simulated state. We construct a query that combines the target requirement, the trajectory history, and the current UI context:
\begin{align}
\label{eq:query}
    Q_t =
    \rev{\{\mathcal{R}_{\text{story}}\}}
    \cup
    \{s_i^{\text{ui}}, a_i \mid (s_i,a_i)\in\tau_n\}
    \cup
    \{s_t^{\text{ui}}\},
\end{align}
where \rev{$\mathcal{R}_{\text{story}}$ is the user story under test and} $s_i^{\text{ui}}$ denotes the UI-description component of state $s_i$.

Given $Q_t$, we apply adaptive-$k$ retrieval~\cite{taguchi2025efficient} independently to each query component $q\in Q_t$. For each $q$, document chunks in $\mathcal{D}$ are ranked by text embedding similarity~\cite{reimers2019sentence} as $[d_1,d_2,\ldots,d_{|\mathcal{D}|}]$, where $\text{sim}(d_i,q)\geq \text{sim}(d_{i+1},q)$. We choose the cutoff at the largest similarity gap \rev{among the top $B$ chunks}:
\begin{align}
\label{eq:k_sele}
    k_q^* =
    \arg\max_{i\in\{1,\ldots,\rev{B}-1\}}
    \left[\text{sim}(d_i,q)-\text{sim}(d_{i+1},q)\right].
\end{align}
\rev{The retrieved context $\mathcal{D}_t$ is the union of the top-$k_q^*$ chunks over all $q\in Q_t$. Because the cutoff falls at the largest similarity drop, a query whose top matches are all strongly relevant keeps more chunks, while one with a sharp drop keeps fewer, adapting the context size without a fixed $k$.}

% \vspace{-1em}
% \input{algorithms/main_algo}
% \vspace{-2em}
\subsubsection{Proposal, Simulation, and Critique}
\label{sec:simulation}

%\texttt{Elite} proposes a requirement-relevant action from the current simulated state, \texttt{Model} predicts the state that should follow from the design documentation, and \texttt{Critic} scores the action and transition against the requirements. The resulting scores update the search tree, while \texttt{Critic}'s textual feedback is reused as hindsight feedback for later expansions at the same node.

\subpara{Elite Agent}
Given the current state $s_t$\rev{,} requirements $\mathcal{R}$, \rev{sibling actions $\mathcal{A}_{\text{siblings}}$, and hindsight feedback $\mathcal{F}$,} \texttt{Elite} proposes the next action:
\begin{align}
\label{eq:elite_sib}
    a_t = \texttt{Elite}_\psi(s_t,\mathcal{R},\mathcal{A}_{\text{siblings}},\mathcal{F}).
\end{align}
The action must be grounded in the state: it can reference only elements listed in $s_t$'s \texttt{visible\_components} and \texttt{available\_actions}, and it should be expressed at a fine interaction granularity, e.g., ``select the earliest available telehealth slot'' rather than ``book an appointment.''

\rev{Conditioning on siblings and feedback reduces redundant branches; $\mathcal{F}$ is the \texttt{Critic} feedback attached to the highest-valued existing child of the node.} If $\mathcal{F}$ identifies a weak or invalid action, \texttt{Elite} refines the proposal within the same test flow. If $\mathcal{F}$ indicates that a previous action was valid, \texttt{Elite} is encouraged to explore a different requirement-relevant branch. Sibling actions further prevent repeated proposals from the same state.

\subpara{Model Agent}
Given the current state $s_t$, action $a_t$, retrieved docs $\mathcal{D}_t$, and trajectory history $\tau_{0:t}$, \texttt{Model} predicts next state:
\begin{align}
\label{eq:model}
    (\hat{s}_{t+1}, c_{\text{wm}})
    =
    \texttt{Model}_\phi(s_t,a_t,\mathcal{D}_t,\tau_{0:t}),
\end{align}
where $\hat{s}_{t+1}$ is the predicted next state and $c_{\text{wm}}\in[0,1]$ is the simulator's self-reported confidence in the predicted state. The predicted state is structured as
\texttt{ui\_description}, \texttt{visible\_components},
\texttt{available\_actions}, and \texttt{ui\_changes}. We do not provide $\mathcal{R}$ directly to \texttt{Model}\rev{, so that predicted states follow the design rather than what the requirements would favour}.

\subpara{Critic Agent}
\texttt{Critic} evaluates the proposed step by comparing the current state, action, and predicted next state against the requirements:
\begin{align}
\label{eq:critic}
    (r_{\text{tran}}, r_{\text{act}}, \mathcal{T}_{\text{flag}}, \mathcal{F})
    =
    \texttt{Critic}_\omega(
    \langle s_t,a_t\rangle \to \hat{s}_{t+1}
    \mid \scriptstyle{\tau_{0:t},\mathcal{R}})
\end{align}
Here, $r_{\text{tran}}\in[-100,100]$ measures transition validity, \rev{negative for contradictions, hallucinated UI, or compound actions}; \rev{$r_{\text{act}}\in[0,1]$} measures \rev{whether the action adds a requirement-relevant test flow not yet covered}; $\mathcal{T}_{\text{flag}}$ indicates whether the goal outcome is executed\rev{, which adds the trajectory to the terminal pool}; and $\mathcal{F}$ is hindsight feedback for later expansions.

To compute the node value, \rev{we rescale $r_{\text{tran}}$ to $[0,1]$ as $\tilde{r}_{\text{tran}}=(r_{\text{tran}}+100)/200$ and combine it with the action quality and \texttt{Model}'s confidence, $V = r_{\text{act}} \cdot c_{\text{wm}} \cdot \tilde{r}_{\text{tran}}$, so that} a node receives a high value only when the action is requirement-relevant, the predicted transition is valid, and the simulator is confident.

\subsubsection{Coverage-Oriented MCTS}
\label{sec:mcts}

The proposal--simulation--critique step evaluates one candidate transition at a time\rev{, and a single rollout can still follow the most likely path and miss alternatives}. We therefore use MCTS to maintain a search tree over simulated trajectories and to allocate exploration toward branches that are both high-quality and underexplored. Algorithm~\ref{alg:saber} presents the procedure.

\subpara{\rev{Expansion and Selection}}
During selection, MCTS traverses the tree from the root to a node for expansion. \rev{A node is expanded until it has $B_{\text{exp}}$ children; only then does selection descend to the non-terminal child that maximises the UCT criterion}~\cite{antoniades2024swe,kocsis2006bandit}:
\begin{align}
\label{eq:uct}
    \text{UCT}(n)
    =
    Q(n)
    + C\sqrt{\frac{\ln N(\text{parent}(n))}{N(n)}}\rev{,}
\end{align}
where $Q(n)$ is the mean value of node $n$, $N(n)$ is its visit count, \rev{and} $N(\text{parent}(n))$ is the visit count of its parent. \rev{Breadth comes from this expansion rule and \texttt{Elite}'s sibling-aware proposals: each node receives $B_{\text{exp}}$ distinct actions, covering different requirement aspects, before any subtree is deepened, while UCT concentrates later iterations on the most valuable branches.} As for termination, a trajectory ends when \texttt{Critic} sets $\mathcal{T}_{\text{flag}}$ or when it reaches the maximum depth $L_{\max}$\rev{, which bounds the accumulation of simulation errors along a trajectory; a node whose two most recent children both score $V<\theta_{\text{ab}}$ is closed}.

\subpara{Backpropagation and Cached Histories}
After \texttt{Critic} assigns the node value $V$, MCTS propagates the value to each ancestor of the expanded node:
\begin{align}
\label{eq:manage}
    % N(n) &\leftarrow N(n)+1, \nonumber\\
    % Q(n) &\leftarrow Q(n)+\frac{V-Q(n)}{N(n)}.
    N(n) \leftarrow N(n)+1, \quad
    Q(n) \leftarrow Q(n)+\frac{V-Q(n)}{N(n)}.
\end{align}
\rev{Each node caches its retrieved documents, hindsight feedback, and agent histories $\mathcal{H}_{\text{node}}=\{\mathcal{H}_{\text{elite}},\mathcal{H}_{\text{model}},\mathcal{H}_{\text{critic}}\}$, which are restored rather than recomputed when the search revisits it, keeping trajectories consistent and saving LLM calls.}

\subsubsection{Discriminator for Post-Search Validation}
\label{sec:discriminator}
\rev{A trajectory can pass every step yet be inconsistent as a whole.} We therefore introduce a \texttt{Discriminator} agent that performs post-search validation before generation. \rev{It checks the $2K$ highest-valued trajectories, where $K$ is the maximum number of scenarios per requirement.} For each candidate trajectory,
\begin{align}
\label{eq:con_check}
    (\rev{\text{sev}}, \text{flow}, \text{reason}) = \text{Discriminator}(\tau, \mathcal{R})
\end{align}
where \rev{$\text{sev} \in \{\text{minor}, \text{major}, \text{critical}\}$ grades the worst flaw}; $\text{flow} \in \{\text{positive}, \text{negative}\}$ classifies the test flow \rev{type;} and $\text{reason}$ explains \rev{the} flaws. \rev{Trajectories graded critical are discarded; minor and major flaws are passed to scenario generation through $\text{reason}$ so that they can be corrected there.}

\subsubsection{Test Scenario Generation}
\label{sec:generation}

The final step transforms validated trajectories into acceptance scenarios that practitioners can inspect and execute. \rev{Valid trajectories are ranked by node value and at most $K$ are kept, $\lceil K/2\rceil$ positive and $\lfloor K/2\rfloor$ negative, with slots that one flow type cannot fill passed to the other, so that happy paths do not crowd out error paths and edge cases.} The scenario generator \texttt{ScenGen} converts each \rev{selected} state-action trajectory\rev{, its flow type, and the Discriminator's reason} into a structured Gherkin-style scenario, a format commonly used in acceptance testing practice~\cite{raharjana2021user}\rev{; it preserves the flow type and} does not relabel a positive trajectory as negative. \rev{Finally, as sibling branches often share most of their actions, two scenarios of a requirement count as near-duplicates when more than a fraction $\delta$ of their aligned actions have word-level Jaccard similarity above 0.6; only the highest-valued scenario of each such cluster is kept.}
\section{Requirements-Augmented Android World}
\label{sec:raw-benchmark}

To evaluate requirements-driven acceptance test generation, we construct and release \ourdata{} (\textbf{R}equirements-Augmented \textbf{A}ndroid \textbf{W}orld), a benchmark that pairs real applications with the specification artifacts needed for this task. \ourdata{} contains 10 open-source Android applications from AndroidWorld~\cite{rawles2024androidworld}, preserving their executable environments while augmenting each application with requirements specifications, design documentation, and practitioner-validated reference test scenarios. The executables are used only during benchmark construction, allowing engineers to check artifacts against observed behaviour; the generation methods evaluated later receive only the validated requirements and design documentation\rev{, together with one start-screen screenshot per application}. We build on open-source applications because their repositories, documentation and executable behaviour provide auditable source material for constructing design-level specifications and reference scenarios. The dataset is available~\cite{repo}.

\subsection{Benchmark Construction Methodology}

\ourdata{} is built from authoritative application artifacts rather than from a model's prior knowledge. For each application, the source material consists of the official repository, application documentation, screenshots, source-code snippets, and AndroidWorld task definitions. An LLM is used only to restructure this source material into design-level business-language artifacts; no artifact is released until it is independently checked and corrected by human experts. This construction process separates two uses of the application. During benchmark construction, engineers may execute the application and inspect its sources to establish ground truth. During method evaluation, the generation systems never \rev{execute} the implementation and receive only the validated requirements\rev{, design documentation, and a start-screen screenshot}. We provide all instructions and rubrics in our repository~\cite{repo}.

The construction proceeds in three stages.

\begin{itemize}[nosep, leftmargin=*]
    \item \textbf{Initial drafting.} For each AndroidWorld task, Claude (claude-sonnet-4.5) reads the task goal, execution steps, screenshots, documentation, and relevant source-code snippets, then drafts three candidate artifacts: user stories in Gherkin format, reference test scenarios derived from the task steps, and design documentation restated from official sources. These drafts are candidates only.

    \item \textbf{Independent expert validation.} Three software engineers with each $\geq 5$ years of SE experience assessed every artifact. They checked that user stories reflect actual application capabilities and clear acceptance criteria; design documentation describes design-level behaviour rather than implementation details; and scenarios are traceable, executable, and paired with verifiable expected behaviour.

    \item \textbf{Reconciliation and revision.} Engineers discussed discrepancies, checked disputed points against application execution and official sources, and revised artifacts until all three agreed on correctness. Substantive changes and rationales were recorded in revision logs~\cite{repo}.
\end{itemize}

\begin{table}[!t]
\footnotesize
\centering
\caption{Statistics of RAW}
\label{tab:dataset_stats}
\renewcommand{\arraystretch}{0.9}
\begin{tabular}{lrrclrrr}
\toprule
\textbf{App} & \textbf{St} & \textbf{Sc} & \textbf{Docs} & \textbf{App} & \textbf{St} & \textbf{Sc} & \textbf{Docs}\\
\midrule
Camera        & 6  & 23 & 25 & Notes        & 9  & 15 & 26 \\
OpenTracks    & 10 & 39 & 35 & OsmAnd       & 8  & 42 & 33 \\
AudioRecorder & 5  & 26 & 51 & Retro        & 8  & 24 & 38 \\
ProExpense    & 8  & 36 & 62 & Markor       & 11 & 42 & 91 \\
Draw          & 3  & 3  & 16 & Clock        & 5  & 6  & 20 \\
\midrule
\multicolumn{8}{c}{\textbf{Total Count:} Stories: 73 \quad Scenarios: 256 \quad Documents: 397} \\
\bottomrule
\end{tabular}
\vspace*{-1em}
\end{table}

Because the final artifacts are verified against observed application behaviour and revised through expert agreement, \ourdata{} reflects human-established ground truth rather than raw model output. The LLM accelerates artifact drafting, but it does not determine the benchmark content. Since construction reconciles the artifacts to consensus, reliability rests on this adjudication process and the recorded revision logs rather than on an inter-annotator coefficient, which would be uninformative once disagreements have been resolved by design.

\subsection{Benchmark Composition}

Table~\ref{tab:dataset_stats} reports the statistics of three artifact types in \ourdata{}.

\begin{itemize}[nosep, leftmargin=*]
    \item \textbf{Requirements specifications.} Each task includes 2 to 5 user stories in Gherkin format~\cite{raharjana2021user}. These stories state the acceptance criteria that generated scenarios should satisfy.

    \item \textbf{Design documentation.} \ourdata{} provides design-level documentation from three views: operation methods describing interaction patterns such as press, long press, and slide; UI design specifications describing interface elements, layouts, and navigation; and functional specifications describing intended behaviour and business logic. These documents capture design intent rather than implementation details. \rev{Each application also includes a screenshot of its start screen fixing the initial state from which test flows start.}

    \item \textbf{Reference test scenarios.} For each user story, \ourdata{} provides engineer-validated reference scenarios. Each scenario gives one valid way to satisfy the requirement, with steps that pair user actions with expected software behaviour. These scenarios are reference solutions rather than exhaustive ground truth, since one user story may admit multiple valid flows and coverage strategies.
\end{itemize}

% Overall, \ourdata{} contains 10 Android applications across utility, productivity, and multimedia domains, with 73 user stories, 256 reference scenarios, and 397 design documents.

\subsection{Evaluation Framework}
\label{sec:evaluation_settings}
\ourdata supports evaluation along two axes: the coverage of \rev{the reference scenarios} and the discovery of valid aspects beyond \rev{them}, where \rev{a novel aspect is a tested behaviour absent from the reference scenarios (e.g., ``verifying settings persist after navigation'').}. We use an LLM as a judge, with Claude (claude-sonnet-4.5\rev{, temperature 0}) \rev{assessing the generated suite of each user story in a single call with two parts: Part A compares the suite with the reference scenarios, and Part B rates its quality. The judge receives the user story, its reference scenarios, and the generated scenarios.} The assessment treats a generated scenario that departs from the reference as acceptable when it \rev{is consistent with the user story and functionally sound} and covers the behaviour through a different but valid test flow, since acceptance testing admits multiple valid solutions for one requirement, unlike fixed expected outputs in unit testing. Because the same model family drafts \ourdata and judges outputs, we check rather than assume the absence of judge bias: the baseline ranking in Sec.\ref{sec:evaluation} does not favour the judge's own model family, and human expert agreement in Sec.\ref{sec:rq2} tracks the scores.

\subpara{\rev{Part A}: Reference-based Assessment} For \rev{each reference scenario}, the judge determines whether any generated scenario covers it at three levels: Fully Covered (complete logical test flow with matching intents and outcomes), Partially Covered (addresses the test flow but lacks complete details), and Not Covered (no generated scenario addresses \rev{it}). We name this $\text{Ref-Cov}$ and compute $\text{Ref-Cov} = \frac{\text{Fully\_Covered}}{\rev{\text{Total\_References}}}$. Since the reference scenario is not the only valid solution for a user story, we also evaluate whether the generated \rev{scenarios identify} novel testing aspects absent from the reference, named $\text{Ref-Nov}$. We classify a novel aspect as Valid (consistent with \rev{the user story}, adds testing value, and contains reasonable functional logic) or Invalid (contradicts \rev{the user story} or contains \rev{non-existent logic, i.e., hallucinated workflows, UI elements, or dependencies}), and compute $\text{Ref-Nov} = \frac{\text{Valid}}{\text{Valid} + \text{Invalid}}$.

\subpara{\rev{Part B}: Subjective Assessment} \rev{Independently of the references, we} assess generated scenarios on five dimensions from prior work~\cite{arora2024generating,wang2025multi}. \rev{Two criteria apply throughout: non-existent logic is a critical failure, and concise scenarios free of redundant steps and boilerplate are rewarded.}
\begin{itemize}[nosep, leftmargin=*]
    \item \textbf{Relevance} measures whether generated scenarios \rev{stay within the scope of the user story}. A scenario may follow different flows and still remain relevant to core requirements.
    \item \textbf{Completeness} differs from Ref-Cov. Rather than measuring alignment with \rev{the reference scenarios}, it assesses whether the generated scenario covers different test flows from a user story perspective, such as happy path, error, and edge cases.
    \item \textbf{Correctness} assesses \rev{that logic is fully grounded in the user story, while punishing scenarios that invent steps contradicting or exceeding it, such as verifying states that are not mentioned or using non-existent buttons.}
    \item \textbf{Understandability} assesses whether the artifacts are clear enough for practitioners to interpret and implement without ambiguity. Scenarios that avoid redundancy and verbose boilerplate across test flows score higher\rev{; verbose or overly technical ones score lower}.
    \item \textbf{Feasibility} evaluates whether \rev{a human tester can execute the scenario without guessing}.
\end{itemize}

\rev{\subpara{Outputs} For each user story, the judge returns} coverage mappings, novel-aspect classifications \rev{with justifications}, dimension scores with \rev{one-sentence} rationales, and an overall recommendation. \rev{We average each metric over the user stories of an application. Overall is the mean of the five dimensions.}

\section{Experimental Results}
\label{sec:evaluation}
\subsection{Research Questions}
Our contributions comprise two components: the \ourname framework and a benchmark \ourdata. We formulate our Research Questions (RQs) as follows:

\begin{itemize}[nosep, leftmargin=*]
    \item \textbf{RQ1}: \textit{How does \ourname perform compared with existing approaches, and does each component contribute to its performance?} We evaluate \ourname on \ourdata against single-agent baselines across several backbones, then ablate one component at a time on a fixed backbone to separate the contribution of each design choice from model capability.

    \item \textbf{RQ2}: \textit{To what extent does the automated evaluation in \ourdata align with human expert judgment?} We examine the consistency of our evaluation framework by having the same domain experts from the data annotation process independently assess generated test scenarios, examining the agreement with the LLM-as-a-judge in \ourdata.

    \item \textbf{RQ3}: \textit{What are the strengths and limitations of \ourname in automated requirements-driven acceptance testing?} Through case studies comparing \ourname with baselines, we qualitatively identify the pros and cons beyond metrics.
\end{itemize}

\subsection{Experimental Settings}
\subsubsection{Baselines and Configurations}
\ourname runs multiple agents on LLM backbones. We compare three groups: single-agent RAG baselines, \ourname variants that change only the backbone, and ablations that disable one component at a time. RAG baselines generate test scenarios in a single pass, \ourname variants test whether the gains depend on the backbone, and the ablations test whether each component contributes.

\subpara{RAG Baselines} \rev{All three} baselines use RAGTAG~\cite{arora2024generating}, which retrieves design documentation once at initialization and generates test scenarios in a single pass without exploration or refinement. \rev{(1) RAG, the default, runs \textit{Gemini-3.0-Flash} at maximum thinking budget. (2) RAG$_\text{Claude}$ uses a stronger model, \textit{Claude-Sonnet-4.5}~\cite{claude-systemcard}. (3) RAG$_\text{ExSample}$ keeps RAG but draws 67 samples per test-flow description (201 calls per user story) and keeps, up to \ourname$_\text{Grok}$'s scenario count per user story, the most mutually dissimilar samples.}

\subpara{\ourname Variants} These keep the full \ourname architecture and change only the backbone, which tests whether the gains come from the design rather than the model. \rev{(4)} \ourname$_\text{Scout}$ uses \textit{Llama-4-Scout}~\cite{llama-4-systemcard}, an open-source 17B model, to test the framework with a small model. \rev{(5)} \ourname$_\text{Grok}$ uses \textit{Grok-4.1-fast}, a lightweight model. \rev{(6)} \ourname$_\text{Gemini}$ uses \textit{Gemini-2.5-Flash-Lite}~\cite{gemini}, the most compact Gemini variant. We intentionally use lightweight or local models, showing that \ourname remains competitive without a strong backbone.

\subpara{Ablations Settings}
Holding the backbone constant separates framework design choices from model capability. We consider three ablations. \rev{(7)} w/o MCTS removes tree search entirely, where agents run once along a single trajectory. This gives a multi-agent single-pass reference, separating the value of search and its coverage-oriented selection from agent decomposition. \rev{(8)} {w/o Dynamic Retrieval} retrieves documentation once at initialisation with fixed-$k$, covering the setting of the static retrieval strategy used by standard RAG. This tests whether trajectory-conditioned retrieval improves grounding during simulated interaction. \rev{(9)} {w/o Discriminator} sends terminal trajectories directly to scenario generation, skipping post-search validation and flow classification. This tests whether step-level MCTS rewards alone are sufficient, or whether whole-trajectory validation is needed before producing final acceptance tests.

\subsubsection{\rev{Implementation Details}}
\label{sec:impl}
\rev{All \ourname variants use the same settings, fixed in preliminary runs: $I=100$ MCTS iterations, $B_{\text{exp}}=3$ children per node, maximum depth $L_{\max}=8$, UCT exploration constant $C=0.5$, abandonment threshold $\theta_{\text{ab}}=0.3$, at most $K=20$ scenarios per requirement (hence $2K=40$ \texttt{Discriminator} checks), and deduplication threshold $\delta=0.7$. Retrieval embeds documents with \texttt{all-MiniLM-L6-v2}~\cite{reimers2019sentence}, with an adaptive-$k$ window of $B=15$. Agents run at temperature 0.1. All prompts are in our repository~\cite{repo}.}

\subsection{RQ1: Performance Analysis and Ablation Study}
\label{sec:rq1}
\begin{table}[!t]
\centering
\caption{Main Performance on \ourdata.}
\label{tab:method_comparison}
\setlength{\tabcolsep}{2pt}
\renewcommand{\arraystretch}{0.9}
\footnotesize
\resizebox{\columnwidth}{!}{%
\begin{threeparttable}
\begin{tabular}{ll | cc | ccccc}
\toprule
\textbf{App} & \textbf{Method} & \textbf{Ref-Cov} & \textbf{Ref-Nov} & \textbf{Rel.} & \textbf{Comp.} & \textbf{Corr.} & \textbf{Und.} & \textbf{Feas.} \\
\midrule
\multirow{6}{*}{Aud.Rec.} & \rev{RAG} & 29.40 & 47.80 & 3.40 & 3.60 & 2.60 & 2.80 & 3.40 \\
 & RAG$_\text{Claude}$ & 42.00 & 37.40 & 2.80 & 4.00 & 2.40 & 2.00 & 3.20 \\
 & \rev{RAG$_\text{ExSample}$} & \rev{\textbf{83.80}} & \rev{61.20} & \rev{3.00} & \rev{4.40} & \rev{2.60} & \rev{2.80} & \rev{3.80} \\
 & \ourname{}$_\text{Scout}$ & 57.80 & 67.60 & 4.00 & 3.60 & 3.80 & \textbf{3.80} & 4.40 \\
 & \ourname{}$_\text{Grok}$ & \rev{83.00} & \textbf{86.20} & \textbf{4.20} & \textbf{4.60} & \textbf{4.20} & 3.60 & \textbf{4.80} \\
 & \ourname{}$_\text{Gem.}$ & 56.40 & 79.40 & 3.60 & 4.20 & 3.20 & 3.60 & 4.20 \\
\midrule
\multirow{6}{*}{Camera} & \rev{RAG} & 42.00 & 62.00 & 3.67 & 4.17 & 3.67 & 3.67 & 4.33 \\
 & RAG$_\text{Claude}$ & 41.33 & 47.67 & 3.17 & 4.67 & 3.17 & 2.17 & 3.00 \\
 & \rev{RAG$_\text{ExSample}$} & \rev{76.50} & \rev{74.67} & \rev{3.83} & \rev{4.50} & \rev{3.67} & \rev{2.83} & \rev{4.33} \\
 & \ourname{}$_\text{Scout}$ & 82.67 & 92.50 & 4.50 & 4.50 & 4.50 & \textbf{4.00} & \textbf{5.00} \\
 & \ourname{}$_\text{Grok}$ & \textbf{97.50} & 93.17 & 4.33 & 4.67 & 4.33 & 3.50 & 4.50 \\
 & \ourname{}$_\text{Gem.}$ & 91.17 & \textbf{100.00} & \textbf{5.00} & \textbf{5.00} & \textbf{5.00} & 4.00 & 5.00 \\
\midrule
\multirow{6}{*}{Clock} & \rev{RAG} & 75.00 & 47.60 & 3.00 & 3.60 & 2.80 & 2.80 & 3.60 \\
 & RAG$_\text{Claude}$ & 65.00 & 37.40 & 3.20 & 4.60 & 3.20 & 2.20 & 4.00 \\
 & \rev{RAG$_\text{ExSample}$} & \rev{\textbf{100.00}} & \rev{64.40} & \rev{3.20} & \rev{4.40} & \rev{3.00} & \rev{2.80} & \rev{4.20} \\
 & \ourname{}$_\text{Scout}$ & \textbf{100.00} & 82.20 & 3.60 & 4.60 & 3.60 & 3.20 & 3.80 \\
 & \ourname{}$_\text{Grok}$ & 100.00 & \textbf{88.60} & \textbf{4.40} & \textbf{4.80} & \textbf{4.00} & 3.20 & \textbf{4.40} \\
 & \ourname{}$_\text{Gem.}$ & 74.00 & 65.40 & 3.40 & 4.20 & 3.40 & \textbf{3.60} & 3.60 \\
\midrule
\multirow{6}{*}{Draw} & \rev{RAG} & 75.00 & 72.00 & \textbf{5.00} & 4.33 & 4.67 & 3.33 & 4.67 \\
 & RAG$_\text{Claude}$ & 65.00 & 55.67 & 3.00 & 4.00 & 3.33 & 2.33 & 4.00 \\
 & \rev{RAG$_\text{ExSample}$} & \rev{\textbf{100.00}} & \rev{96.67} & \rev{4.67} & \rev{\textbf{5.00}} & \rev{4.67} & \rev{3.67} & \rev{\textbf{5.00}} \\
 & \ourname{}$_\text{Scout}$ & \textbf{100.00} & 69.00 & 4.33 & 4.67 & 3.67 & \textbf{4.00} & 4.67 \\
 & \ourname{}$_\text{Grok}$ & 100.00 & \textbf{100.00} & 5.00 & \textbf{5.00} & \textbf{5.00} & 4.00 & \textbf{5.00} \\
 & \ourname{}$_\text{Gem.}$ & 100.00 & 100.00 & 5.00 & 5.00 & 5.00 & 4.00 & 5.00 \\
\midrule
\multirow{6}{*}{Markor} & \rev{RAG} & 34.55 & 46.64 & 3.45 & 2.91 & 3.09 & 3.00 & 3.64 \\
 & RAG$_\text{Claude}$ & 45.36 & 59.73 & 3.73 & \textbf{4.55} & 3.82 & 2.82 & 4.18 \\
 & \rev{RAG$_\text{ExSample}$} & \rev{\textbf{78.55}} & \rev{72.55} & \rev{3.82} & \rev{4.36} & \rev{3.45} & \rev{3.27} & \rev{4.27} \\
 & \ourname{}$_\text{Scout}$ & 46.18 & 46.00 & 3.09 & 3.09 & 3.00 & \textbf{3.82} & 3.64 \\
 & \ourname{}$_\text{Grok}$ & 60.82 & 60.27 & 3.27 & 3.55 & 3.27 & 3.45 & 3.64 \\
 & \ourname{}$_\text{Gem.}$ & \rev{63.45} & \textbf{84.64} & \textbf{4.36} & 3.91 & \textbf{3.91} & 3.45 & \textbf{4.36} \\
\midrule
\multirow{6}{*}{Notes} & \rev{RAG} & 71.33 & 51.11 & 3.56 & 4.56 & 2.89 & 3.33 & 4.00 \\
 & RAG$_\text{Claude}$ & 61.33 & 43.00 & 3.11 & 4.56 & 2.78 & 2.11 & 3.44 \\
 & \rev{RAG$_\text{ExSample}$} & \rev{\textbf{100.00}} & \rev{60.00} & \rev{3.22} & \rev{4.56} & \rev{3.00} & \rev{2.78} & \rev{3.89} \\
 & \ourname{}$_\text{Scout}$ & \textbf{100.00} & 90.33 & \textbf{4.56} & \textbf{4.78} & \textbf{4.22} & \textbf{3.67} & \textbf{4.78} \\
 & \ourname{}$_\text{Grok}$ & 100.00 & \textbf{90.89} & 4.33 & 4.78 & 4.00 & 3.33 & 4.33 \\
 & \ourname{}$_\text{Gem.}$ & 93.00 & 79.78 & 4.00 & 4.44 & 3.67 & 2.89 & 4.33 \\
\midrule
\multirow{6}{*}{Op.Tra.} & \rev{RAG} & 27.50 & 39.40 & 2.60 & 3.60 & 2.30 & 3.10 & 2.70 \\
 & RAG$_\text{Claude}$ & 52.10 & 43.60 & 3.00 & 4.00 & 2.90 & 2.40 & 3.30 \\
 & \rev{RAG$_\text{ExSample}$} & \rev{76.10} & \rev{51.10} & \rev{2.70} & \rev{4.10} & \rev{2.40} & \rev{2.70} & \rev{3.20} \\
 & \ourname{}$_\text{Scout}$ & 55.70 & 79.90 & 4.20 & 4.20 & 4.00 & \textbf{3.90} & 4.40 \\
 & \ourname{}$_\text{Grok}$ & 76.70 & \textbf{95.40} & \textbf{4.80} & \textbf{4.80} & \textbf{4.40} & 3.70 & \textbf{4.70} \\
 & \ourname{}$_\text{Gem.}$ & \textbf{77.20} & 93.50 & 4.50 & 4.80 & 4.20 & 3.60 & 4.50 \\
\midrule
\multirow{6}{*}{OsmAnd} & \rev{RAG} & 30.25 & 61.25 & 3.50 & 4.00 & 3.38 & 3.12 & \rev{4.12} \\
 & RAG$_\text{Claude}$ & 36.75 & 75.00 & \textbf{4.25} & \textbf{4.75} & \textbf{5.00} & 2.88 & 4.00 \\
 & \rev{RAG$_\text{ExSample}$} & \rev{45.12} & \rev{\textbf{80.50}} & \rev{4.00} & \rev{4.25} & \rev{3.62} & \rev{\textbf{3.38}} & \rev{\textbf{4.50}} \\
 & \ourname{}$_\text{Scout}$ & 46.00 & 62.75 & 3.50 & 3.50 & 3.12 & \rev{3.25} & 4.00 \\
 & \ourname{}$_\text{Grok}$ & 60.50 & 69.00 & 3.62 & 4.25 & 3.12 & 2.75 & 4.00 \\
 & \ourname{}$_\text{Gem.}$ & \textbf{65.75} & \rev{77.50} & 3.75 & 4.38 & 3.50 & 3.25 & 4.12 \\
\midrule
\multirow{6}{*}{ProExp.} & \rev{RAG} & 50.62 & 34.25 & 3.50 & 4.00 & 2.62 & 2.75 & 3.50 \\
 & RAG$_\text{Claude}$ & 41.38 & 35.12 & 2.75 & 4.12 & 2.50 & 2.12 & 3.25 \\
 & \rev{RAG$_\text{ExSample}$} & \rev{65.62} & \rev{66.12} & \rev{3.50} & \rev{3.75} & \rev{2.75} & \rev{3.12} & \rev{\textbf{4.00}} \\
 & \ourname{}$_\text{Scout}$ & 51.12 & 47.50 & 2.88 & 3.25 & 2.62 & 2.88 & 3.88 \\
 & \ourname{}$_\text{Grok}$ & 70.38 & 55.38 & 3.38 & 4.38 & 2.88 & 3.00 & 3.38 \\
 & \ourname{}$_\text{Gem.}$ & \textbf{75.12} & \textbf{82.88} & \textbf{4.00} & \textbf{4.62} & \textbf{3.62} & \textbf{3.25} & \textbf{4.00} \\
\midrule
\multirow{6}{*}{Retro} & \rev{RAG} & 34.00 & 35.62 & 3.12 & 4.12 & 2.38 & 3.00 & 3.75 \\
 & RAG$_\text{Claude}$ & 34.25 & 50.00 & 3.50 & 4.25 & 3.38 & 2.38 & 3.75 \\
 & \rev{RAG$_\text{ExSample}$} & \rev{\textbf{79.88}} & \rev{69.50} & \rev{3.62} & \rev{4.50} & \rev{3.12} & \rev{2.88} & \rev{\textbf{4.25}} \\
 & \ourname{}$_\text{Scout}$ & 68.00 & 73.38 & 4.25 & 4.00 & 3.38 & 3.38 & \rev{4.12} \\
 & \ourname{}$_\text{Grok}$ & \rev{78.75} & \textbf{84.50} & \textbf{4.50} & \textbf{4.62} & \textbf{3.62} & 3.38 & 4.00 \\
 & \ourname{}$_\text{Gem.}$ & 54.88 & 72.62 & 4.12 & 3.88 & 3.50 & \textbf{3.50} & 4.00 \\
\bottomrule
\end{tabular}
\begin{tablenotes}
\item \textit{Note:} Ref-Cov and Ref-Nov are percentages (0-100); the 5 quality dimensions are mean scores (1-5). Best results within each application in bold.
\end{tablenotes}
\end{threeparttable}
}
\vspace{-1em}
\end{table}

\subpara{Performance against baselines} Table~\ref{tab:method_comparison} reports results across all 10 applications. \ourname leads on every dimension while running on smaller and cheaper backbones than RAG$_\text{Claude}$, so its advantage cannot be read as a model-strength effect. Both \rev{single-pass} baselines sit far below \ourname on the primary objectives (average Ref-Cov near 47 for both, against 82.8 for \ourname$_\text{Grok}$), and \rev{swapping the default RAG, which already reasons at maximum thinking budget, for a stronger model in RAG$_\text{Claude}$} does not narrow this gap. The bottleneck of single-pass generation, therefore, lies in exploration rather than \rev{model strength}, since a strong model reasoning once still cannot enumerate the requirement space that acceptance testing demands. Besides, \rev{more samples raise coverage but not grounding. RAG$_\text{ExSample}$ lifts average Ref-Cov from 47.0 to 80.6, close to \ourname$_\text{Grok}$ (82.8), yet its relevance, correctness, and understandability stay near RAG's, and \ourname leads on these and on valid novel aspects in most applications. The extra samples mostly reword RAGTAG's three test flows rather than add new ones.}

The variant comparison supports the same reading. \ourname$_\text{Scout}$, built on a 17B open model, still surpasses both commercial baselines on coverage while producing the most concise and readable scenarios, which suits resource-constrained use. \ourname$_\text{Grok}$ is the most balanced across dimensions, and \ourname$_\text{Gem.}$ recovers the most valid aspects beyond the reference. That three backbones of different size and family all outperform the baselines points to the framework, not any single model, as the source of the gains.

\begin{table}[t]
\centering
\caption{Ablation results on \ourdata.}
\label{tab:ablation}
\setlength{\tabcolsep}{3pt}
\renewcommand{\arraystretch}{0.7}
\footnotesize
\begin{threeparttable}
\begin{tabular}{l ccc cc}
\toprule
Method & \makecell{Ref-Cov} & \makecell{Ref-Nov} & \makecell{Over-all} & \makecell{\#Scen.} & \makecell{Scen./US} \\
\midrule
\ourname$_\text{Grok}$ & \textbf{82.77} & \textbf{82.34} & \textbf{4.06} & 353 & 4.84 \\
\midrule
w/o MCTS              & 39.11 & 79.16 & 3.38 & 62  & 0.85 \\
w/o Dynamic Retrieval & 37.45 & 54.29 & 2.68 & 232 & 3.18 \\
w/o Discriminator     & 42.80 & 53.14 & 2.83 & 275 & 3.77 \\
\bottomrule
\end{tabular}
\begin{tablenotes}
\item \noindent \textit{Note:} \#Scen.\ is the total scenarios generated; Scen./US is per user story.
\end{tablenotes}
\end{threeparttable}
\vspace{-2em}
\end{table}

\subpara{Ablation}
Table~\ref{tab:ablation} isolates where these gains originate, and each removed component degrades a separate axis. Removing search (w/o MCTS) collapses Ref-Cov from 82.77 to 39.11 while Ref-Nov stays high, and the configuration emits under one scenario per user story, so a single multi-agent rollout still finds locally plausible flows but, without exploration, cannot cover the requirement space, the same failure that limits single-pass methods. Removing dynamic retrieval (w/o Dynamic Retrieval) gives the lowest coverage and overall quality, even though it generates enough scenarios, and the drop in overall quality, with the judge flagging hallucinated UI and scope drift, shows that initial retrieval grounds the high-level requirement but not the evolving state, leaving later steps without the detail they depend on. Removing post-search validation (w/o Discriminator) again yields many scenarios, yet lowers overall quality and novelty, since step-level rewards do not guarantee that a complete trajectory holds together as an acceptance test. Search supplies coverage, retrieval supplies grounding, and the Discriminator supplies whole-trajectory validity, so removing any one harms a different property, and the full result depends on their combination rather than a single mechanism.

\begin{rqtakebox}
{\textbf{Finding for RQ1}}\textit{\ourname surpasses \rev{the} single-agent baselines on every dimension while running on smaller backbones, including a 17B open model. \ourname$_\text{Grok}$ is overall the best. \rev{More samples raise the baseline's coverage but not its correctness or validity.} The advantage follows from the architecture rather than stronger models. The ablations trace this to three complementary components: search drives coverage, trajectory-conditioned retrieval grounds later steps, and post-search validation secures whole-trajectory validity, removing any one of which degrades a different axis.}
\end{rqtakebox}
\vspace*{-0.5em}

\subsection{RQ2: Validation of Automated Evaluation}
\label{sec:rq2}
We examine \ourdata's evaluation through human expert assessment, where three software engineers independently evaluated \ourname$_\text{Grok}$, examining human-LLM alignment. Table~\ref{tab:comprehensive_agreement} presents inter-annotator agreement.

\subpara{Human-LLM Agreement Analysis} Comparing automated LLM-as-judge scores (RQ1) with human evaluations (RQ2) shows close alignment. Human scores closely track automated assessments across quality dimensions: relevance (4.98 vs 4.18), completeness (4.93 vs 4.54), correctness (4.76 vs 3.88), understandability (4.99 vs 3.90), and feasibility (4.91 vs 4.28). While human scores trend 0.88 points higher on average, reflecting expert contextual knowledge, both produce the same ranking. Both identify the same challenging cases: AudioRecorder and Camera receive the lowest correctness scores from both (human: 4.53, 4.67; LLM: 3.80, 4.50), while simpler applications (Draw, Clock) achieve near-perfect scores from both (human: 5.00, 4.87; LLM: 5.00, 4.00). This is consistent with the automated evaluation capturing the quality differences experts recognise.

\begin{table*}[!t]
\centering
\caption{Comprehensive Inter-Annotator Agreement Analysis Across Applications and Evaluation Dimensions}
\label{tab:comprehensive_agreement}
\renewcommand{\arraystretch}{0.8}
\setlength{\tabcolsep}{2pt}  % Reduce column separation (default is 6pt)
\resizebox{\textwidth}{!}{%
\begin{threeparttable}
\begin{tabular}{l|rrrr|rrrr|rrrr|rrrr|rrrr|rrrr|rrrr}
\toprule
& \multicolumn{4}{c|}{\textbf{Ref-Cov}} & \multicolumn{4}{c|}{\textbf{Ref-Nov}} & \multicolumn{4}{c|}{\textbf{Relevance}} & \multicolumn{4}{c|}{\textbf{Completeness}} & \multicolumn{4}{c|}{\textbf{Understand.}} & \multicolumn{4}{c|}{\textbf{Correctness}} & \multicolumn{4}{c}{\textbf{Feasibility}} \\
\cmidrule(lr){2-5} \cmidrule(lr){6-9} \cmidrule(lr){10-13} \cmidrule(lr){14-17} \cmidrule(lr){18-21} \cmidrule(lr){22-25} \cmidrule(lr){26-29} 
\textbf{APP} & \rotatebox{90}{\textbf{Mean}} & \rotatebox{90}{\textbf{SD}} & \rotatebox{90}{\textbf{Agr\%}} & \rotatebox{90}{\textbf{Min}} & \rotatebox{90}{\textbf{Mean}} & \rotatebox{90}{\textbf{SD}} & \rotatebox{90}{\textbf{Agr\%}} & \rotatebox{90}{\textbf{Min}} & \rotatebox{90}{\textbf{Mean}} & \rotatebox{90}{\textbf{SD}} & \rotatebox{90}{\textbf{Agr\%}} & \rotatebox{90}{\textbf{Min}} & \rotatebox{90}{\textbf{Mean}} & \rotatebox{90}{\textbf{SD}} & \rotatebox{90}{\textbf{Agr\%}} & \rotatebox{90}{\textbf{Min}} & \rotatebox{90}{\textbf{Mean}} & \rotatebox{90}{\textbf{SD}} & \rotatebox{90}{\textbf{Agr\%}} & \rotatebox{90}{\textbf{Min}} & \rotatebox{90}{\textbf{Mean}} & \rotatebox{90}{\textbf{SD}} & \rotatebox{90}{\textbf{Agr\%}} & \rotatebox{90}{\textbf{Min}} & \rotatebox{90}{\textbf{Mean}} & \rotatebox{90}{\textbf{SD}} & \rotatebox{90}{\textbf{Agr\%}} & \rotatebox{90}{\textbf{Min}} \\
\midrule
Aud.Rec. & 98.67 & 5.16 & 80.0 & 80 & 94.67 & 9.15 & 20.0 & 80 & 4.73 & 0.59 & 40.0 & 3 & 4.40 & 1.06 & 20.0 & 2 & 5.00 & 0.00 & 100.0 & 5 & 4.53 & 0.64 & 20.0 & 3 & 4.93 & 0.26 & 80.0 & 4 \\
Camera & 100.00 & 0.00 & 100.0 & 100 & 94.44 & 9.22 & 33.3 & 80 & 5.00 & 0.00 & 100.0 & 5 & 5.00 & 0.00 & 100.0 & 5 & 5.00 & 0.00 & 100.0 & 5 & 4.67 & 0.49 & 16.7 & 4 & 5.00 & 0.00 & 100.0 & 5 \\
Clock & 100.00 & 0.00 & 100.0 & 100 & 98.67 & 5.16 & 80.0 & 80 & 5.00 & 0.00 & 100.0 & 5 & 4.87 & 0.35 & 60.0 & 4 & 5.00 & 0.00 & 100.0 & 5 & 4.87 & 0.35 & 60.0 & 4 & 4.93 & 0.26 & 80.0 & 4 \\
Draw & 100.00 & 0.00 & 100.0 & 100 & 100.00 & 0.00 & 100.0 & 100 & 5.00 & 0.00 & 100.0 & 5 & 5.00 & 0.00 & 100.0 & 5 & 5.00 & 0.00 & 100.0 & 5 & 5.00 & 0.00 & 100.0 & 5 & 5.00 & 0.00 & 100.0 & 5 \\
Markor & 100.00 & 0.00 & 100.0 & 100 & 99.39 & 3.48 & 90.9 & 80 & 5.00 & 0.00 & 100.0 & 5 & 5.00 & 0.00 & 100.0 & 5 & 5.00 & 0.00 & 100.0 & 5 & 4.73 & 0.63 & 45.5 & 3 & 4.88 & 0.42 & 72.7 & 3 \\
Notes & 100.00 & 0.00 & 100.0 & 100 & 100.00 & 0.00 & 100.0 & 100 & 5.00 & 0.00 & 100.0 & 5 & 5.00 & 0.00 & 100.0 & 5 & 5.00 & 0.00 & 100.0 & 5 & 4.89 & 0.32 & 66.7 & 4 & 4.85 & 0.36 & 55.6 & 4 \\
Op.Tra. & 100.00 & 0.00 & 100.0 & 100 & 99.33 & 3.65 & 90.0 & 80 & 5.00 & 0.00 & 100.0 & 5 & 5.00 & 0.00 & 100.0 & 5 & 5.00 & 0.00 & 100.0 & 5 & 4.87 & 0.43 & 80.0 & 3 & 4.93 & 0.25 & 80.0 & 4 \\
OsmAnd & 100.00 & 0.00 & 100.0 & 100 & 99.17 & 4.08 & 87.5 & 80 & 5.00 & 0.00 & 100.0 & 5 & 4.96 & 0.20 & 87.5 & 4 & 4.96 & 0.20 & 87.5 & 4 & 4.79 & 0.51 & 50.0 & 3 & 4.96 & 0.20 & 87.5 & 4 \\
ProExp. & 100.00 & 0.00 & 100.0 & 100 & 98.33 & 5.65 & 75.0 & 80 & 5.00 & 0.00 & 100.0 & 5 & 5.00 & 0.00 & 100.0 & 5 & 4.96 & 0.20 & 87.5 & 4 & 4.71 & 0.55 & 25.0 & 3 & 4.92 & 0.28 & 75.0 & 4 \\
Retro & 100.00 & 0.00 & 100.0 & 100 & 100.00 & 0.00 & 100.0 & 100 & 5.00 & 0.00 & 100.0 & 5 & 4.88 & 0.34 & 75.0 & 4 & 5.00 & 0.00 & 100.0 & 5 & 4.56 & 0.63 & 50.0 & 3 & 4.81 & 0.40 & 62.5 & 4 \\
\midrule
\textbf{Overall} & \textbf{99.91} & \textbf{1.39} & \textbf{98.6} & \textbf{80} & \textbf{98.63} & \textbf{5.17} & \textbf{80.8} & \textbf{80} & \textbf{4.98} & \textbf{0.17} & \textbf{95.9} & \textbf{3} & \textbf{4.93} & \textbf{0.35} & \textbf{87.7} & \textbf{2} & \textbf{4.99} & \textbf{0.10} & \textbf{97.3} & \textbf{4} & \textbf{4.76} & \textbf{0.52} & \textbf{50.7} & \textbf{3} & \textbf{4.91} & \textbf{0.31} & \textbf{76.7} & \textbf{3} \\
\bottomrule
\end{tabular}
\begin{tablenotes}
\item \textit{Note:} Mean = Mean score, SD = Standard Deviation, Agr\% = Agreement percentage, Min = Minimum score. n = number of user stories.
% Ref-Cov = Reference Coverage (0-100 scale); Ref-Nov = Reference Novelty (0-100 scale); Completeness (1-5 scale); Understand. = Understandability (1-5 scale); Correctness (1-5 scale); Feasibility (1-5 scale); Relevance (1-5 scale).
\end{tablenotes}
\end{threeparttable}
}
\vspace{-1em}
\end{table*}

\subpara{Inter-Annotator Agreement and Qualitative Insights} We report strict exact-match agreement, the proportion of user stories on which all three annotators assign the identical score. This is a conservative criterion, since it gives no credit for adjacent ratings, so a 4-4-5 split counts as a disagreement; the near-ceiling values therefore understate rather than overstate consistency. Agreement is high across most dimensions: relevance (95.9\%), understandability (97.3\%), feasibility (76.7\%), Ref-Cov (98.6\%), and Ref-Nov (80.8\%). Correctness shows the lowest exact-match agreement (50.7\%) alongside a high mean (95.16\%), which indicates the disagreement falls between adjacent high scores rather than over whether a scenario is correct. Correctness is the hardest dimension to judge identically because it requires the deepest reasoning about whether a scenario's logic truly satisfies the requirement.

Post-evaluation discussions revealed divergent perspectives on \ourname's behavior across application complexity levels. For multimedia applications (AudioRecorder, Camera), one annotator noted: \textit{``The interaction logic for audio and video is different, [the model] might not understand it well''}, suggesting domain-specific challenges. For simpler applications (Draw, Clock), another annotator observed: \textit{``[The method] performs too well because the software is too simple''}, indicating potential over-exploration in constrained feature spaces. We address these observations through a case study in RQ3.

\begin{rqtakebox}
{\textbf{Finding for RQ2}}\textit{Human expert scores are consistent with the automated judge: both identify the same challenging applications (AudioRecorder, Camera) and the same high-quality ones (Draw, Clock), with the same ranking despite human scores trending 0.88 points higher. Because the annotators constructed \ourdata, we treat this as a consistency check on the rubric rather than independent validation.}
\end{rqtakebox}
\vspace*{-0.5em}

\subsection{RQ3: Qualitative Analysis and Case Studies}

To understand \ourname's practical strengths and limitations, we present a case study from AudioRecorder and summarise patterns observed across all 10 applications in \ourdata.

\noindent\textbf{Requirement}: ``As a first-time user, I want to configure recording settings when first launching the app, so that I can customize the audio quality and format for my recordings.''

\noindent\textbf{Performance}: \ourname$_\text{Grok}$ achieved perfect Ref-Cov (100/100) and Ref-Nov (100/100), with high LLM scores in Relevance (5/5), Completeness (5/5), Correctness (5/5), and Feasibility (5/5). Understandability scored lower (3/5) due to ``significant redundancy'' from exhaustive exploration. Human evaluators scored Relevance (3/5) and Completeness (2/5) lower, noting scenarios exploring theme/naming preferences beyond core audio quality settings. \ourname generated 8 scenarios total; we present two representative examples:

\begin{tcolorbox}[breakable,colback=green!5, colframe=green!50!black, title=\textbf{Scenario 3: Multiple Quality Parameters (Comprehensive)}, fonttitle=\bfseries\footnotesize, fontupper=\footnotesize, left=1pt, right=1pt, top=1pt, bottom=1pt, arc=1mm, boxrule=0.8pt,]
\footnotesize
\textbf{Preconditions}: Audio Recorder app displays default recording opening page; first-time launch with factory settings; menu button accessible

\textbf{Steps}:
\begin{enumerate}[nosep, leftmargin=12pt]
    \item User taps Menu button to access settings interface
    \item User changes audio format (e.g., from default M4A to WAV)
    \item User selects higher sample rate (e.g., 48 kHz instead of 44.1 kHz)
    \item User increases bitrate setting (e.g., 192 kbps instead of 128 kbps)
    \item User taps Save/Apply button to apply all changes
    \item User verifies settings persistence by re-entering settings menu
    \item User confirms recording interface displays all updated quality specs
\end{enumerate}

\textbf{Expected}: All changes apply successfully; settings persist across navigation; interface reflects new format (WAV), sample rate (48 kHz), etc.
% and bitrate (192 kbps)
\end{tcolorbox}

\begin{tcolorbox}[
  breakable,
  colback=orange!5,
  colframe=orange!60!black,
  title=\textbf{Scenario 1: Format Selection (Alternative Valid Flow)},
  fonttitle=\bfseries\footnotesize,
  fontupper=\footnotesize,
  left=2pt, right=2pt, top=2pt, bottom=2pt,
  arc=1.5mm,
  boxrule=0.8pt
]
\textbf{Preconditions}: Audio Recorder app displays default recording opening page; menu button accessible

\textbf{Steps}:
\begin{enumerate}[nosep, leftmargin=12pt]
    \item User taps Menu button to open settings
    \item User scrolls to locate format selection option
    \item User taps alternative format option (WAV instead of M4A default)
    \item User taps Apply button to confirm format change
    \item User verifies format persistence by returning to settings
    \item User returns to recording opening page and observes specs display
\end{enumerate}

\textbf{Expected}: Format selection updates; settings persist; recording interface displays WAV format

% \vspace{2pt}
\textcolor{orange!80!black}{\textbf{Note}: Scenarios 2 (sample rate only) and 4 (channels only) follow an identical structure, differing only in the parameter changed. All include steps 5–6 for persistence verification despite Scenario 3 already validating this behavior comprehensively.}
\end{tcolorbox}

\subpara{Results Analysis} \textbf{Strengths:} Scenario 3 exemplifies multi-parameter testing with clear step-by-step validation grounded in requirements (5/5 Correctness from both LLM and 4.76/5 human agreement). The systematic workflow correctly models combined settings changes, file size impact awareness, and persistence across navigation, showing that \ourname captures AudioRecorder's interaction logic. The other scenarios in this APP represent valid alternative test flows that individually verify format, sample rate, and channel parameters. Scenarios also explore documented features (context menu access, theme/naming preferences) and alternative UI test flows, achieving 5/5 Ref-Nov by discovering testing aspects beyond reference scenarios. \textbf{Limitations:} While coverage is broad, \ourname also generates valid but partially overlapping scenarios. \rev{Suite-level deduplication (Sec.~\ref{sec:generation}) removes scenarios with near-identical action sequences, but scenarios that share a structure while varying one parameter, such as Scenarios 2 and 4 here, differ in enough words to fall below the threshold and remain.} Human annotators perceived theme/naming scenarios as scope deviation (Relevance: 3/5), while the LLM scored 5/5 since these features are explicitly documented. This disagreement reflects requirement ambiguity rather than generation errors. For simple applications with constrained settings, MCTS-based exhaustive exploration sometimes produces redundant coverage. The tradeoff is a design choice: broad exploration versus consolidated efficiency. \ourname achieves high correctness on all applications, over-exploration occurs primarily in simple applications with fewer than 5 user stories, and domain-specific challenges arise in multimedia applications requiring specialized interaction knowledge.

\subpara{Cost Analysis}
We estimate the per-requirement token and runtime cost of each paradigm. A single-pass LLM baseline without retrieval makes three generation calls per requirement, one per test-flow description, using about 1.7K input and 3.5K output tokens. A RAG baseline makes the same three calls but augments each prompt with retrieved documentation, raising input to about 2.7K tokens with similar output. \ourname{} runs a larger structured search: with 100 MCTS iterations, three agents per iteration, up to 40 discriminator checks, and 20 scenario-generation calls, the upper bound is 361 calls per requirement. A requirement finished in about 5-10 minutes on the lightweight Gemini backbone, against under one minute for single-pass RAG. For acceptance testing, where coverage and quality outweigh generation time, this latency is acceptable.

\ourname$_{\text{Gemini}}$ stays cost-comparable to the Claude baselines despite its search, because Gemini-2.5-Flash-Lite is priced at \$0.1/\$0.4 per million input/output tokens against Claude-4.5-Sonnet at \$3/\$15. At these prices RAG$_{\text{Claude}}$ costs about \$0.1-0.2 per requirement and \ourname$_{\text{Gemini}}$ costs about \$0.2-0.4 per requirement, depending on the explored and retained trajectories. So although \ourname{} issues far more model calls than a single-pass baseline, the dollar cost stays within roughly twice that of RAG$_{\text{Claude}}$, and the ablations (Sec.~\ref{sec:rq1}) show the gains track the removed components rather than call volume, indicating that architecture rather than inference budget drives the improvement. \rev{Spending more on the baseline does not buy the same result: RAG$_\text{ExSample}$ costs about \$0.84 per requirement, mostly thinking tokens, four times \ourname, and still trails it in correctness and validity (Sec.~\ref{sec:rq1}).} Annotators also valued the search tree itself: one noted that reading through the branches \ourname{} considered helped them \textit{``brainstorm edge cases and alternative test flows I hadn't thought of,''} useful for requirements engineering and design validation beyond testing. This interpretability is absent in single-shot generation.

\begin{rqtakebox}
    {\textbf{Finding for RQ3}}\textit{The case study reveals a design tradeoff: \ourname prioritizes broad coverage, producing valid scenarios with partial overlap in constrained spaces. The explicit search tree provides interpretability advantages absent in black-box generation, serving as a collaborative artifact for requirements engineering. \ourname stays cost-competitive despite its multi-agent search, since it does not require a strong backbone.}
\end{rqtakebox}
\vspace*{-0.5em}
\section{Threats to Validity}
\label{sec:threats}
\textbf{Construct Validity.} \ourdata scores scenarios by reference-aspect coverage, valid novel aspects, and five quality dimensions, which capture specification grounding but not downstream fault detection or tester productivity.
% \rev{The generated scenarios are not executed, so fault detection is not measured.} \rev{Reference coverage is taken from the judge as reported; a manual check found its coverage verdicts somewhat generous, e.g., counting a reference covered by several scenarios more than once.} 
Claude drafts \ourdata and also serves as a judge, raising a circular evaluation concern. This is constrained on two sides: \ourdata is extracted from authoritative sources and revised by three experts to human-established ground truth, not model output; and the rankings run against judge bias, since RAG$_\text{Claude}$ would benefit most yet trails \ourname on every non-Claude backbone, with gains holding across Llama, Grok, and Gemini. RQ2 expert scores follow the same ranking; since those experts built \ourdata, we read RQ2 as a consistency check rather than independent validation.
\textbf{Internal Validity.} Because \ourname searches more than single-pass baselines, the ablations isolate each component on a fixed backbone, attributing the gains to search, retrieval, and trajectory validation rather than inference budget alone. We report per-application exact-match agreement; per-item scores and chance-corrected statistics will accompany the extended benchmark. Hyperparameters were set from preliminary runs \rev{(Sec.~\ref{sec:impl})}, and configurations were run once at temperature~\rev{0.1, so run-to-run variance is not measured}.
\textbf{External Validity.} \ourdata covers 10 open-source Android applications and functional acceptance scenarios, reflecting a generic development procedure.
\section{Conclusion}
\label{sec:conclusion}

Acceptance testing needs an oracle for correct behaviour, and that oracle cannot be the implementation, since it is the artifact under test. We presented \ourname, which supplies the missing oracle from the specification: an \texttt{Elite} agent proposes requirements-relevant actions, a \texttt{Model} agent simulates the resulting state from the design, a \texttt{Critic} agent judges validity and coverage against the requirements, and a \texttt{Discriminator} validates whole trajectories before they become scenarios. By embedding these roles in \rev{MCTS}, \ourname reframes acceptance test generation as lookahead exploration over specified behaviour rather than one-shot writing, and never treats the unverified implementation as ground truth. To evaluate this setting, we constructed and released \ourdata, the first benchmark for requirements-driven acceptance testing, pairing 10 real Android applications with requirements, design documentation, and practitioner-validated reference scenarios. On \ourdata, \ourname roughly doubles reference coverage over single-agent RAG baselines while running on smaller backbones, including a 17B open model, so the gains follow from the architecture rather than a stronger model; the ablations attribute them to search, trajectory-conditioned retrieval, and post-search validation, each securing a different property. Future work includes \rev{semantic deduplication of scenarios that vary only one parameter, robustness to incomplete documentation, and executing the generated scenarios on the applications, including with seeded faults, to measure fault detection}.

% \section{Data Availability}
% \label{sec:data-availability}
% \ourname and \ourdata are published in \cite{repo}.
% To support reproducibility and transparency, we make all materials associated with this work publicly available. Our artifact package includes: (1) the complete \ourdata benchmark containing 10 Android applications with 73 user stories, reference test scenarios, and automated evaluation rubrics; (2) the full implementation of \ourname, including the MCTS-based test scenario generation framework with Neural World Model integration.

% The anonymous repository is accessible at: \url{https://anonymous.4open.science/r/RAW-Requirements-Augmented-Android-World-270E/}

% Upon acceptance, we will archive all artifacts in a permanent digital repository (e.g., Zenodo or Software Heritage) and release them under appropriate open-source licenses (MIT License for code, CC-BY 4.0 for data) to ensure long-term accessibility and reusability for the research community.

\balance
\bibliographystyle{ieeetr}
\bibliography{ref}
\end{document}